# Magnetohydrodynamic Investigations of the Magnetic Mirror Dipole

Jinhai Li[1,2,3*], Jiejun Wang[4], Teng Liu[4], Guoshu Zhang[4]

（1. National Key Laboratory of Uranium Resources Exploration-Mining and Nuclear Remote Sensing, Nanchang 330013, China, 2.Engineering Research Center of Nuclear Technology Application, East China University of Technology, Nanchang 330013, China, 3.Jiangxi Province Key Laboratory of Nuclear Physics and Technology, East China University of Technology, Nanchang 330013, China, 4.School of Nuclear Science and Engineering, East China University of Technology, Nanchang 330013, China）

**Magnetic dipole has long been widely recognized as highly promising confinement platforms for fusion research. Nevertheless, this configuration still encounters a set of persistent, unresolved engineering bottlenecks, including robust superconducting coil levitation, reliable cryogenic cooling, loss of closed flux surfaces, and the requirement for excessively large vacuum vessel volumes. To address these fundamental limitations, we propose an innovative magnetic mirror dipole concept and perform a series of dedicated numerical simulation studies. Here we show， magnetohydrodynamic simulations carried out using the DEGS code yield a peak plasma pressure of 5 MPa, a peak ion temperature of 52.6 keV, an energy confinement time of 56.4 s, and a peak plasma density of $2.97×10^{20}$ $m^{-3}$. The derived net D-D fusion power reaches 9.4 MW with a fusion gain factor Q of 0.66. With in-plasma accumulation of D-D-produced tritium accounted for, fusion ignition becomes achievable at a tritium fraction above 1.5%. Compared with Kesner's baseline design, the present magnetic mirror dipole scheme exhibits a significant quantitative improvement in fusion performance. This configuration is therefore promising for D-D fusion applications, offering a pathway to bypass the tritium self-sufficiency challenge inherent to D-T systems. The magnetic mirror dipole thus serves as a highly competitive and technically viable candidate for future commercial fusion development.**

The dipole fusion concept was originally inspired by satellite observations of planetary magnetospheres, which demonstrate that centrally peaked plasma pressure profiles emerge naturally as the solar wind drives plasma circulation and heating[1-6]. The levitated dipole enables steady-state operation with an extremely simple reactor layout. The system only requires two coils and an oversized vacuum chamber: the floating coil and the levitation coil, where the latter provides stable support to eliminate particle losses from mechanical supports and current leads[7-9]. The large vacuum chamber ensures the plasma pressure gradient stays below the instability threshold during heating, until ignition is achieved[4]. In this closed field line system, the plasma can be fully stabilized in both the inner good-curvature region and the outer "bad curvature" region via plasma compressibility[10,11].

However, two key technical bottlenecks remain unresolved in current dipole fusion research. First, the levitation coil required to suspend the dipole coil breaks the horizontal symmetry and degrades the dipole magnetic field integrity[12], with a fraction of field lines intercepted by the vacuum vessel wall, ultimately degrading plasma confinement performance. Second, an extremely large vacuum vessel (e.g., 30 m radius[4]) is required for megawatt-level fusion power, while high-density plasma is confined only in the narrow region adjacent to the dipole coil. This not only severely limits the effective fusion reaction volume[4], but also introduces major challenges for neutron shield design.

A core reason for the mandatory extremely large vacuum vessel is the rapid radial decay of ion density and plasma pressure, which follows the scaling law in references[2,13]:$n(r) \propto r^{-4}$, $P(r) \propto r^{-4\gamma}$. This rapid decay arises from the steep radial dependence of the magnetic field, which follows the scaling relation[14]$B(r) \propto r^{-3}$. The fusion power density scales linearly with the square of plasma beta ($\beta=2\mu_0 p/B^2$) and the fourth power of the magnetic field[4,15], expressed as $P_{\text{fus}} \propto \beta^2 B^4$.Coordinated elevation of $\beta$ and magnetic field strength is identified as the dominant route to improve fusion power density, reduce device footprint and enhance reactor cost-effectiveness. While high $\beta$ is readily achievable in dipole configurations, the absolute magnetic field in most operational regions remains relatively low. As fusion power scales with the fourth power of magnetic field, the impact of field magnitude on fusion performance is far more pronounced. Enhancing the average magnetic field gradient in the dipole confinement region thus becomes another critical research priority.

## Magnetic Mirror Dipole

In conventional dipole configurations, the magnetic field permeates all surrounding free space, leading to rapid radial decay of field strength. The only viable approach to boost magnetic field magnitude is to constrain the spatial extent of the field distribution, which requires high-performance magnetic shielding materials. Superconductors are ideal candidates for this purpose due to their exceptional diamagnetic properties. Enclosing the dipole coil in a hermetically sealed superconducting enclosure fully confines all magnetic flux inside the vacuum vessel[16], drastically reducing the dipole field footprint and enabling a substantial enhancement of usable magnetic field strength.

As illustrated in Figure 1, the two magnetic mirror dipole configurations differ mainly in their superconducting coil geometries, both energized at 60 MA·turns. The intrinsic Meissner effect of superconductors nearly completely excludes magnetic field from the coil bulk. The coils adopt innovative cylindrical or tubular geometries, instead of the single toroidal coil in conventional levitated dipoles, to maximize effective plasma confinement volume while minimizing the magnet assembly footprint. The left configuration uses a small-radius tubular coil, producing a strong inner magnetic field with the external field dropping to ~0.1 T (solid curve, Figure 2(a)). The right configuration employs a large-radius cylindrical coil, yielding a 3 T peak magnetic field in the inner region surrounding the coil (dashed curve, Figure 2(a)).

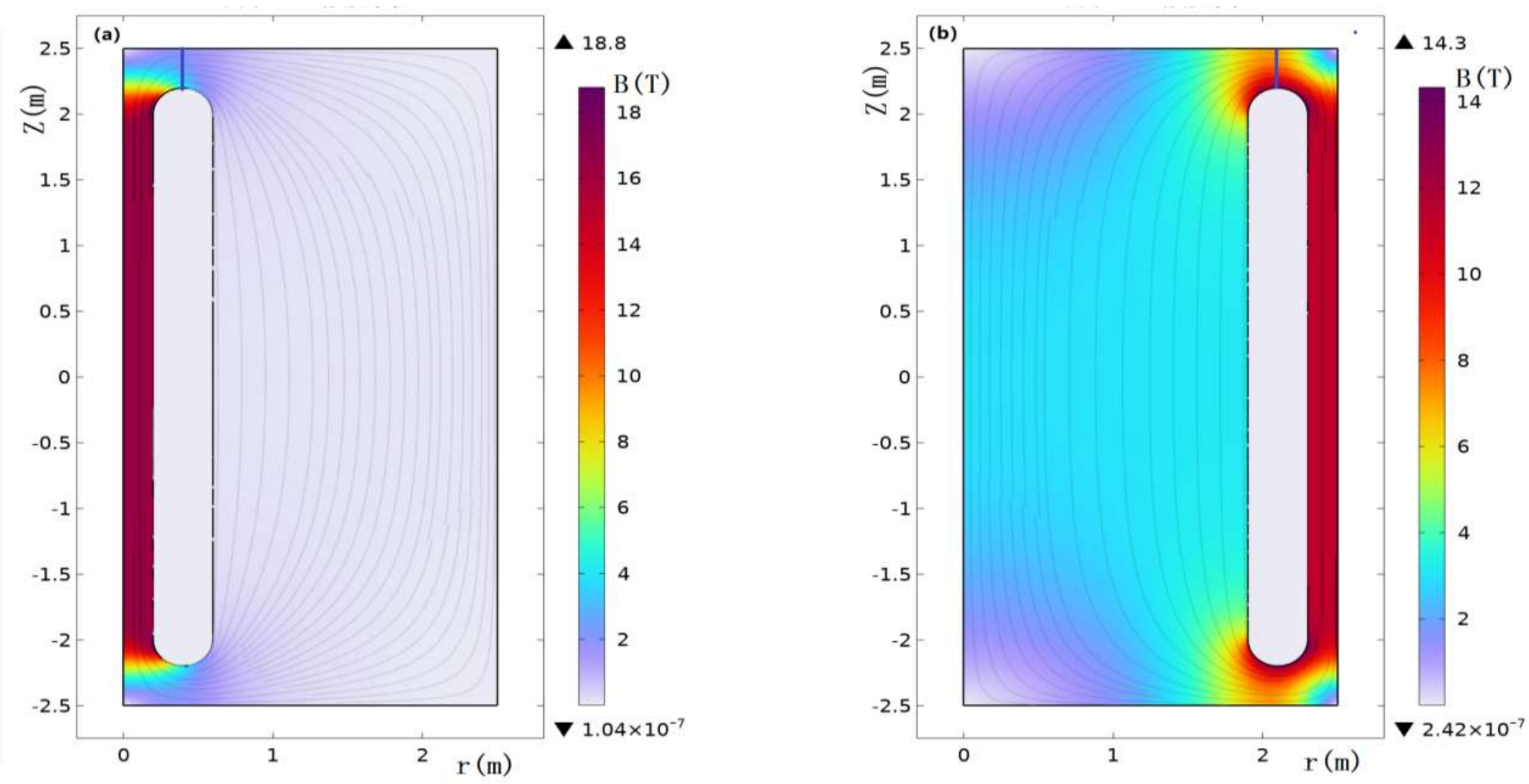

**Fig.1**Two models of the magnetic mirror dipole

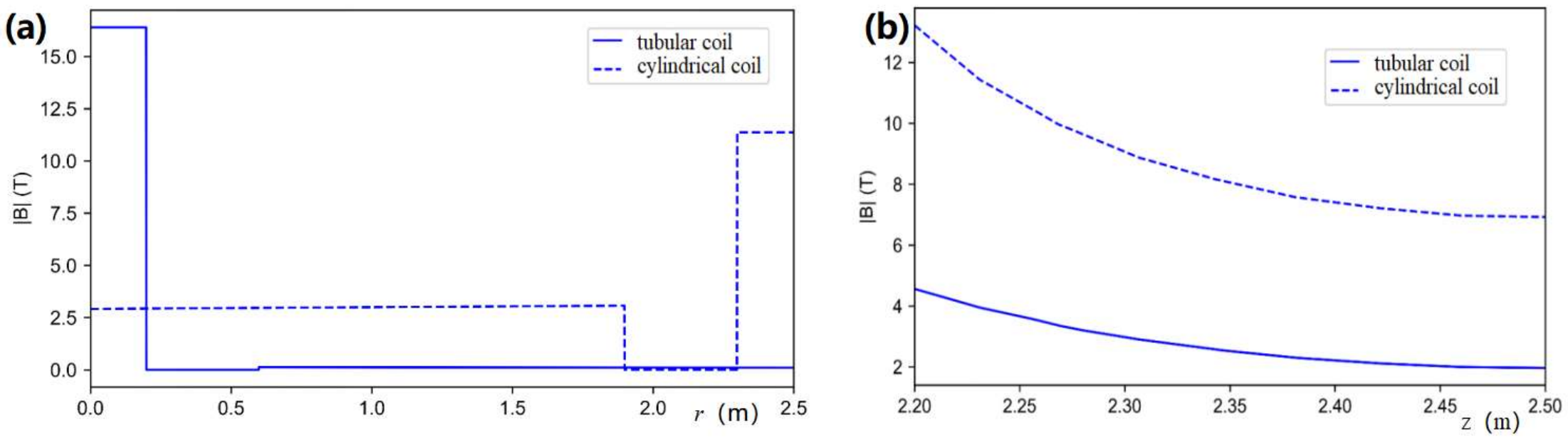

**Fig.2** The magnetic field profile: (a) on the symmetry midplane (b) in the annular gap between the two end faces of the superconducting coil and the surrounding superconducting enclosure.

The four boundaries of the computational domain are set as Dirichlet conditions, constraining magnetic field lines parallel to the boundaries. This implies the regions outside the top, bottom and right boundaries are occupied by perfect diamagnetic superconductors, with their detailed structures not shown in the schematic. Figure 2(b) presents the magnetic field profile along the blue reference line in Figure 1, corresponding to the gap between the superconducting coil end faces and the surrounding superconducting enclosure. The field in this gap region is lower than the peak field inside the tubular coil, but significantly higher than the field levels in the inner and outer peripheral regions of the cylindrical coil.

The intense magnetic field generated in the inter-coil gap can effectively mirror the majority of fusion ions via magnetic reflection. As this modified configuration is derived from the fundamental dipole field topology, the proposed structure is formally defined as the magnetic mirror dipole (MMD).

## Magnetohydrodynamic Equilibrium and Stability

As the cylindrical MMD configuration provides a fusion confinement region with significantly higher magnetic field, MHD simulations are performed exclusively on this large-radius cylindrical MMD scheme using the Dipole Equilibrium Grad-Shafranov solver（DEGS) code[17,18].

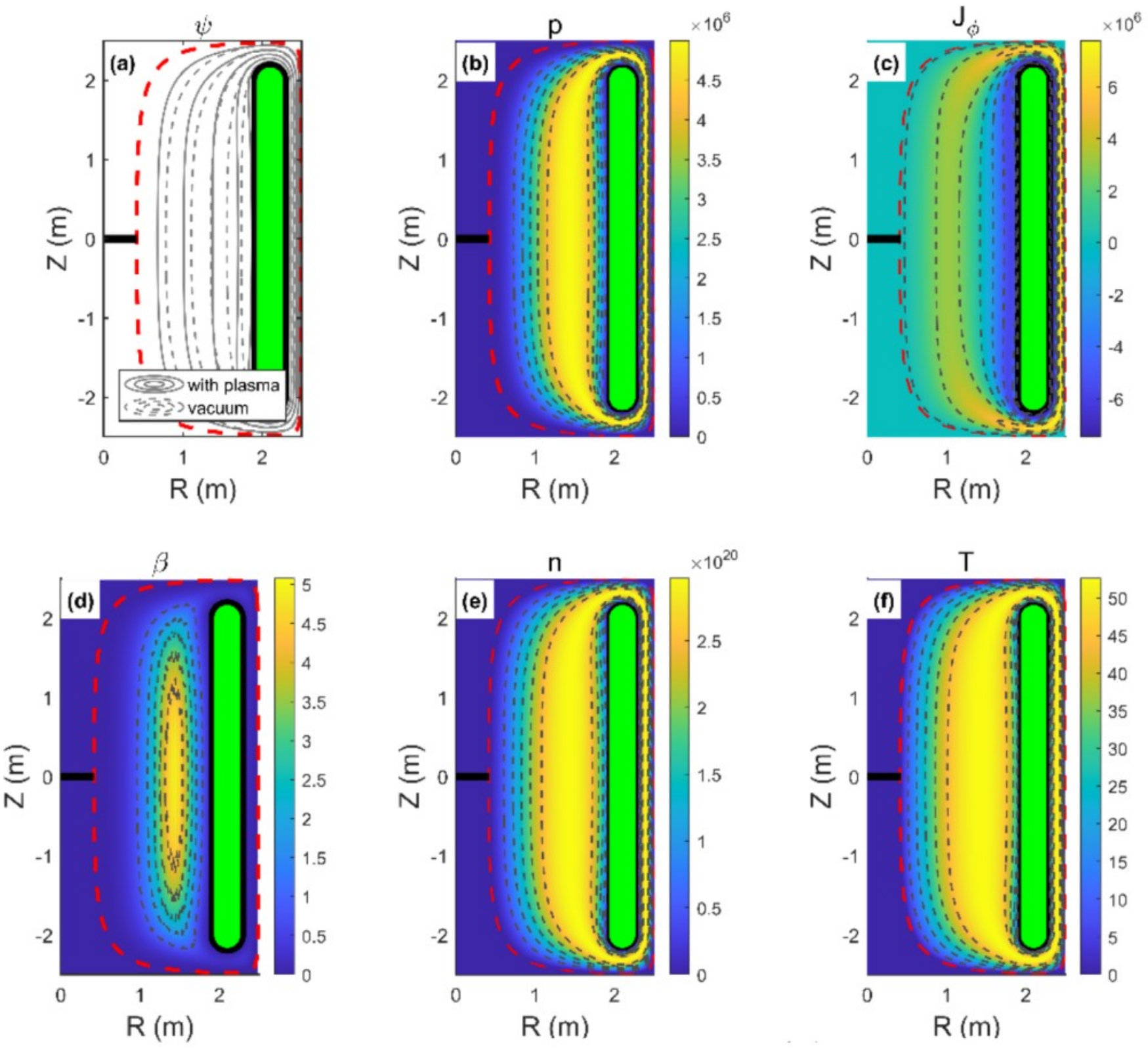

**Fig. 3** Two-dimensional equilibrium distributions (coil boundary and outer confinement interface overlaid): (a) poloidal magnetic flux $\psi$ contours (solid) vs. vacuum field contours (dashed); (b) plasma pressure $p$; (c) toroidal current density $j_{\psi}$; (d) plasma beta $\beta$; (e) plasma density $n$; (f) plasma temperature $T$

In the MMD plasma, key parameters including pressure, $\beta$, toroidal current density, plasma density and temperature are intrinsically coupled. For simulation initialization, besides the excitation current generating the confining field, the initial peak plasma pressure and its spatial profile must be explicitly specified. The DEGS code iteratively solves the Grad–Shafranov (G-S) equation to obtain self-consistent equilibrium distributions of pressure and associated plasma parameters. Due to the confined spatial extent of magnetic field and plasma in MMD, the Garnier-cosine model[19,20] is better suited as the pressure probing function.

$$p(\psi) = \frac{p_0}{2}\left[1 - \cos\left(\frac{2\pi(\psi-\psi_{max})}{\psi_{min}-\psi_{max}}\right)\right] \tag{1}$$

In Figure 3(a), the poloidal magnetic flux $\psi$ contours show that the plasma current diamagnetic effect significantly modifies the magnetic surface topology. Owing to this diamagnetic effect, the magnetic surfaces exhibit an overall inward contraction (toward low-R direction) relative to the vacuum field contours (dashed lines).

The maximum converged peak pressure obtained after iterative calculation is about $5\times10^6$ Pa. Any value exceeding this threshold will lead to non-convergence of the iteration process. The converged pressure profile shown in Figure 4(b) closely follows the Garnier cosine function, with the pressure peak located at $r$=1.42 m inside the cylindrical coil. Furthermore, the peak positions of $\beta$, plasma density, and plasma temperature are perfectly collocated with the pressure peak.

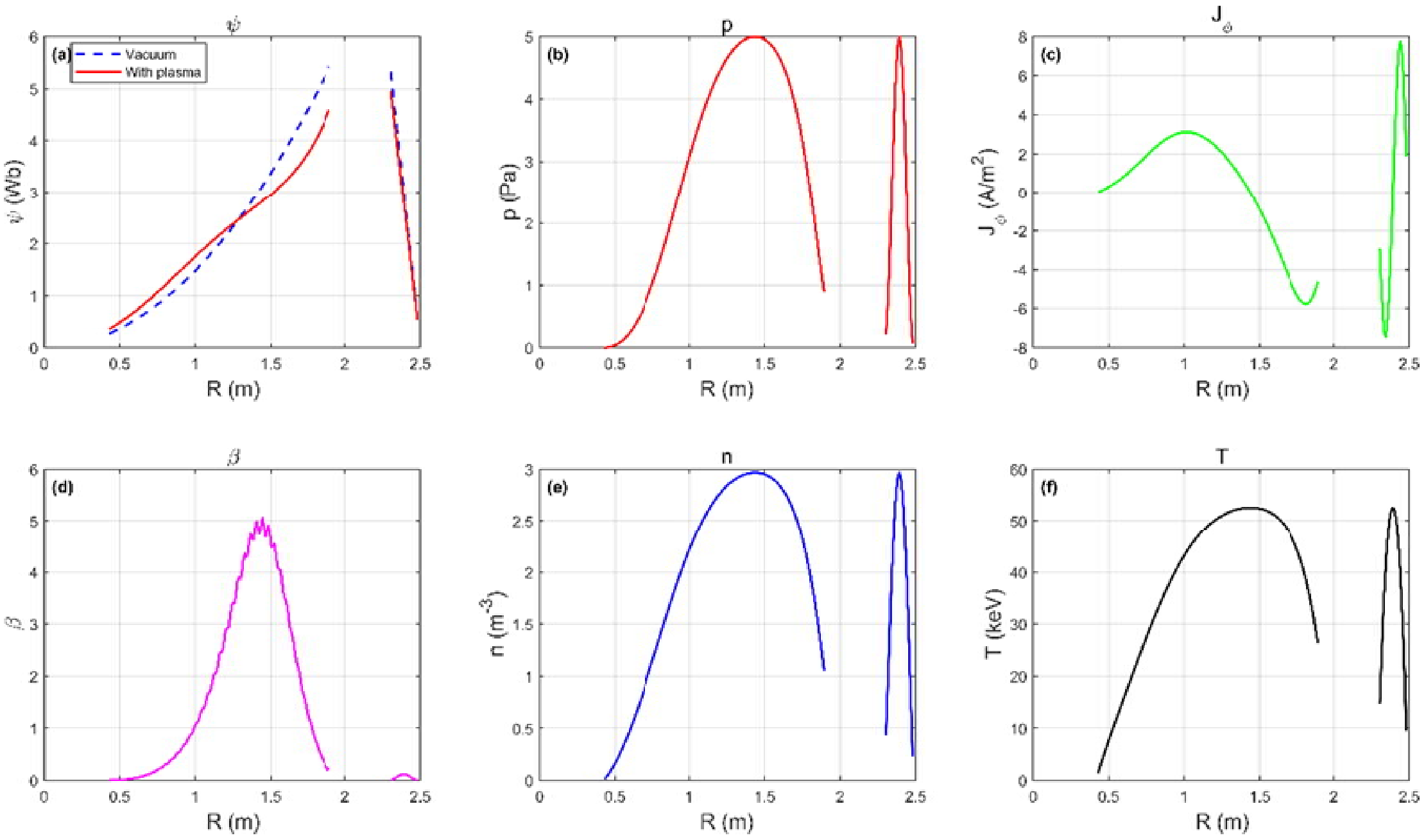

**Fig. 4** Radial profile at the midplane (Z=0): (a) Poloidal magnetic flux$\psi$(vacuum field: dashed line; equilibrium state: solid line); (b) plasma pressure$p$; (c) toroidal current density$j_\psi$; (d) plasma beta$\beta$; (e) plasma density $n$; (f) plasma temperature T.

The $\beta$ reaches a peak value of approximately 4.79 in the immediate vicinity of the pressure maximum (Fig. 4d), and maintains $\beta>1$ across a substantial fraction of the plasma volume. This local high-beta characteristic shows good qualitative agreement with the high-beta plasma regime experimentally observed in the RT-1 device[21].The plasma density and plasma temperature both attain their respective maxima at the pressure peak, with peak values of$n_0=2.97\times10^{20}$ $m^{-3}$and$T$=52.6 keV, as shown in panels (e) and (f) of Figure 4.

The toroidal current density forms a double-ring structure with alternating positive and negative signs (Fig. 4c): in the inner ring spanning $r$=0.42 m–1.4 m—where the magnetic limiter, with a radius of 0.42 m, is positioned at the geometric center of the MMD device —$j_\psi<0$, with a peak magnitude of approximately $-2.74\times10^6$ $A/m^2$ located at $r$=0.98m; in the outer ring ($r\approx$1.4–1.8 m), $j_\psi>0$with a peak magnitude of approximately$5.4\times10^6$ $A/m^2$ located at $r$=1.8m. The volume integral of the toroidal current density yields a total plasma current of$I_p\approx-3.34\times10^6$ A. This alternating-sign double-ring structure is a direct consequence of the sign reversal of the Garnier pressure profiled $p/\mathrm{d}\psi$ on the two sides of the pressure peak: $\mathrm{d}p/\mathrm{d}\psi>0$ inside the pressure peak, while $\mathrm{d}p/\mathrm{d}\psi<0$ outside the pressure peak.

All four key quantities — $\beta$, plasma pressure, plasma density, and plasma temperature — share a common radial peak position at 2.4 m, which resides on the outboard side of the cylindrical coil within the radial interval $r$=2.3m–2.5 m. The peak values of plasma pressure, density, and temperature on the outboard side of the cylindrical coil are nearly identical to their inboard counterparts, while $\beta$ is substantially suppressed, as the outboard magnetic field strength is approximately four times the inboard value. The maximum peak magnitude of the toroidal current density on the outboard side of the cylindrical coil is $7.02×10^6$ $A/m^2$, while its minimum peak magnitude reaches $-7.34×10^6$ $A/m^2$. The volume integral of the toroidal current density yields a total plasma current of $I_p≈-5.0×10^5$ A. Accordingly, the toroidal current inside the cylindrical coil is 6.6 times larger than its counterpart on the outboard side, as the magnetic mirror effect in the gap reflects a large fraction of ions, suppressing their cross-field transport from the inboard region to the outboard region of the coil.

In summary, the fundamentally distinct magnetic field profile in Figure 2, compared with the conventional magnetic dipole, yields markedly different radial profiles of $\beta$, plasma pressure, plasma density, and plasma temperature[7,17,18,22-25]. While these parameter profiles are superior to those in conventional dipoles, the MHD interchange mode stability of the resulting plasma remains an open research topic requiring dedicated systematic analysis.

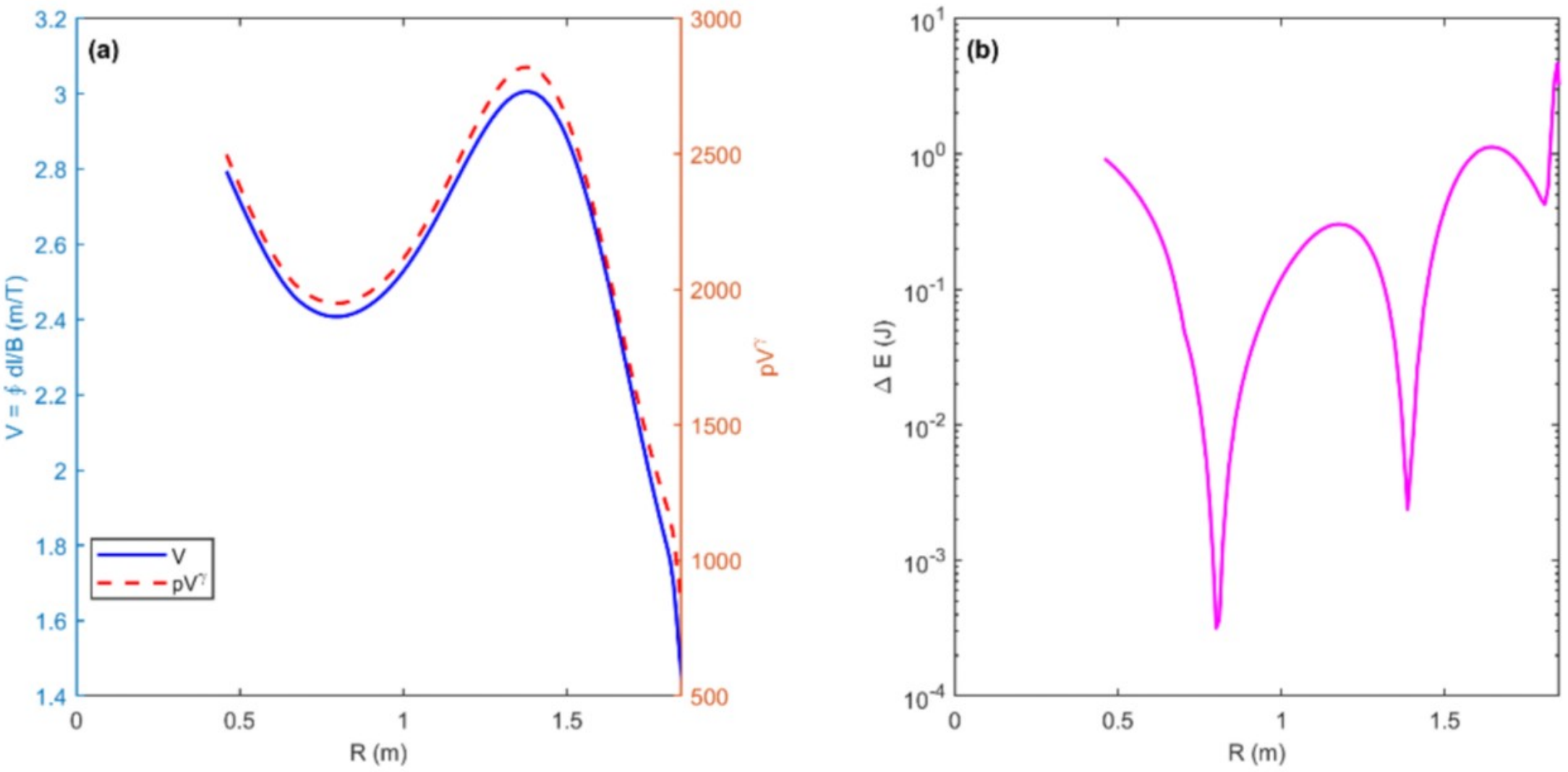

**Fig. 5** Stability analysis based on adiabatic invariants: (a) Profiles of the specific volume $V(\psi)$ and the adiabatic invariant $pV^{\gamma}$ on magnetic surfaces; (b) Distribution of the stability criterion $\Delta E$ across the entire magnetic surface set, where the condition $\Delta E>0$ is satisfied for all magnetic surfaces.

Within the framework of ideal MHD, the interchange mode stability of dipole magnetic traps is governed by the adiabatic invariant criterion. Under the adiabatic condition $pV^{\gamma}$=constant— where $p$ denotes the plasma pressure, $V$ is the differential flux tube volume defined as $V \equiv \oint \mathrm{d}l/B$, and $\gamma=5/3$— an interchange of two adjacent flux tubes does not alter the global pressure profile[11,13,26-28].Furthermore, the MHD interchange mode stability of the plasma is rigorously determined by the sign of the potential energy variation $\Delta E$ induced by the pairwise interchange of two adjacent flux tubes. The plasma is stable for $\Delta E>0$, unstable for $\Delta E<0$, and resides at the marginal stability threshold when $\Delta E=0$. The explicit form of the potential energy functional $\Delta \mathrm{E}$ is given as follows[13].

$$\Delta E=V^{-\gamma}\delta(pV^{\gamma})\delta V \tag{2}$$

In Figure 4(a), the radial profile of the adiabatic invariant $pV^{\gamma}$ inside the cylindrical coil is governed by the specific volume $V(\psi)$, and its distribution deviates distinctly from that of the conventional dipole field configuration[13]. Nevertheless, the potential energy variation $\Delta E$ remains positive across the entire plasma domain, which guarantees global MHD stability of the plasma.

## Fusion Power and Energy Balance Analysis

While D-T fusion is the most technologically tractable pathway to practical fusion energy deployment, its long-term commercialization is severely constrained by two interlinked bottlenecks: strict closed-loop tritium self-sufficiency via blanket breeding, and limited economically extractable global lithium reserves. Against this background, D-D fusion is widely recognized as the ultimate long-term target for fusion energy development. As its ignition conditions are far more demanding than D-T fusion, the catalyzed D-D scheme has been extensively explored as a feasible intermediate pathway to reduce core plasma performance requirements[2,4].

To achieve self-sustained D-D fusion ignition, the peak plasma pressure must exceed 5 MPa[4], and the peak pressure from the Section 3 MHD equilibrium simulation fully meets this requirement. By integrating the radial physical quantity profiles in Fig. 3 and using the formulation in reference[29], key D-D and D-T fusion performance parameters are derived and summarized in Table 1, where $P_{\alpha}$ denotes the charged fusion product power contributing to plasma heating. The superconducting coil cross-section consists of a 2 m × 0.4 m rectangular section and two 0.4 m diameter semicircular end caps.

Table 1 Key fusion performance parameters of the magnetic dipole

| Parameter | DD in MMD | DT in MMD | Kesner I | KesnerII |
| --- | --- | --- | --- | --- |
| Vac. Vessel radius(m) | 2.5 | | 30 | |
| Plasma volume($m^3$) | 67.7 | | 269 | |
| Coil major radius(m) | 2.1 | | 9 | |
| Coil cross sectional area ($m^2$) | 1.73 | | 1.54 | |
| Coil current(MA·T) | 60 | | 35.9 | 30 |
| Peak plasma pressure(MPa) | 5 | | 5.4 | 4.1 |
| Peak pressure radius, $R_p$(m) | 1.42 | | 10.3 | |
| B field at $R_p$(T) | 3 | | 2.1 | 1.5 |
| Peak $\beta$ | 4.79 | | 3.1 | 5.9 |
| Peak plasma density($10^{20}m^{-3}$) | 2.97 | | 5.7 | 4.4 |
| Edge plasma density($10^{19}m^{-3}$) | 10.5 | | 0.37 | |
| Peak plasma Temp.(keV) | 52.6 | | 30-41 | 30-37 |
| Edge plasma Temp.(keV) | 26.3 | | 0.4 | 0.4 |
| $P_{fus}$(MW) | 9.40 | 161.96 | 610 | 384 |
| $P_{\alpha}$(MW) | 3.10 | 18.21 | - | - |
| $P_{brems}$(MW) | 11.95 | | 430 | 362 |
| $P_{cycl}$(MW) | 0.13 | | - | - |
| $P_{rad}$(MW) | 12.1 | | - | - |
| $P_{loss}$(MW) | 5.17 | | - | - |
| $P_{heat}$(MW) | 14.16 | -0.944 | - | - |
| $\tau_E$(s) | 56.4 | | 5.1 | 6.7 |
| $Q$ | 0.66 | ignition | - | - |

While Nevins[30] showed that self-sustaining D-D fusion cycles are precluded in conventional tokomaks due to unavoidable fusion ash accumulation, the MMD topology’s inherent combination of ultra-high beta, long energy confinement time and moderate particle confinement makes such devices ideally suited as D-D-based fusion power sources.

As shown in Table 1, the three-product peak value of the MMD device reaches $9.0×10^{23}$KeV-s/$m^3$, which theoretically satisfies the threshold for D-D ignition[31,32]. Under the assumption that half of the charged fusion product power is deposited for plasma heating, the corresponding fusion gain Q is calculated to be 0.66; when the full charged fusion product power contributes to plasma heating, Q approaches unity.

Catalyzed D-D fusion is the only viable pathway to ignition. If tritium bred from D-D reactions remains long-confined in the MMD device and subsequently undergoes fusion reactions, the total released fusion energy is sufficient to attain ignition, eliminating the tritium self-sufficiency issue from external tritium feed. Parameter scanning shows ignition can be achieved at 1.5% tritium fraction in plasma, delivering a fusion power of 161.96 MW.

Compared with Kesner’s reference design[4], the conventional magnetic dipole delivers higher fusion power, due to its larger peak pressure radius and corresponding larger total plasma volume. The MMD design, by contrast, requires a higher coil current, while its energy confinement time$\tau_E$is ~10 times the value in Kesner’s work, owing to its superior magnetic confinement performance.

## Discussion

The critical feasibility determinant of this scheme is whether the plasma can confine over 1.5% of the generated tritium ions. As shown in the 3D rendering in Fig. 6, the interior of the superconducting coil provides sufficient volume for the cyclotron gyration of these energetic ions. The nearly uniform magnetic field inside the coil (Fig. 2) keeps the axial gyroradius of energetic ions approximately constant. Under 3 T field, D-D bred tritium has a cyclotron gyroradius of 8.4 cm. The plasma radial profile FWHM in Fig. 4(e) is ~1.1 m. The annular gap between coil end faces and the superconducting vacuum vessel is 0.3 m, while the radial clearance between coil outer radius and vessel inner radius is 0.2 m. This confirms the new tritium ions can be readily confined. Still, the effects of fusion-born energetic particles on MHD equilibrium and global fusion performance remain an open topic for future dedicated investigation.

If tritium and He-3 ions from D-D fusion are sufficiently confined by the MMD device, more subsequent nuclear reactions will occur in the plasma as shown in Eq.(2)[33], further boosting total fusion power. Among all fusion products defined in Eq. (2), protons from D-$He^3$ fusion have the maximum cyclotron gyroradius under the 3 T MMD field, with an upper limit of 18 cm.

$$
\left\{
\begin{array}{c}
\mathrm{D + D \xrightarrow{50\%} T(1.01MeV) + p(3.02MeV)} \\
\mathrm{D + D \xrightarrow{50\%} He^3(0.82MeV) + n(2.45MeV)} \\
\mathrm{D + T \rightarrow He^4(3.5MeV) + n(14.1MeV)} \\
\mathrm{D + He^3 \rightarrow He^4(3.6MeV) + p(14.7MeV)} \\
\mathrm{T + T \rightarrow He^4 + 2n + 11.3MeV} \\
\mathrm{T + He^3 \xrightarrow{51\%} He^4(4.8MeV) + p + n + 12.1MeV} \\
\mathrm{T + He^3 \xrightarrow{43\%} He^4(4.8MeV) + D(9.5MeV)} \\
\mathrm{T + He^3 \xrightarrow{6\%} He^5(1.89MeV) + p(9.46MeV)}
\end{array}
\right. \tag{2}
$$

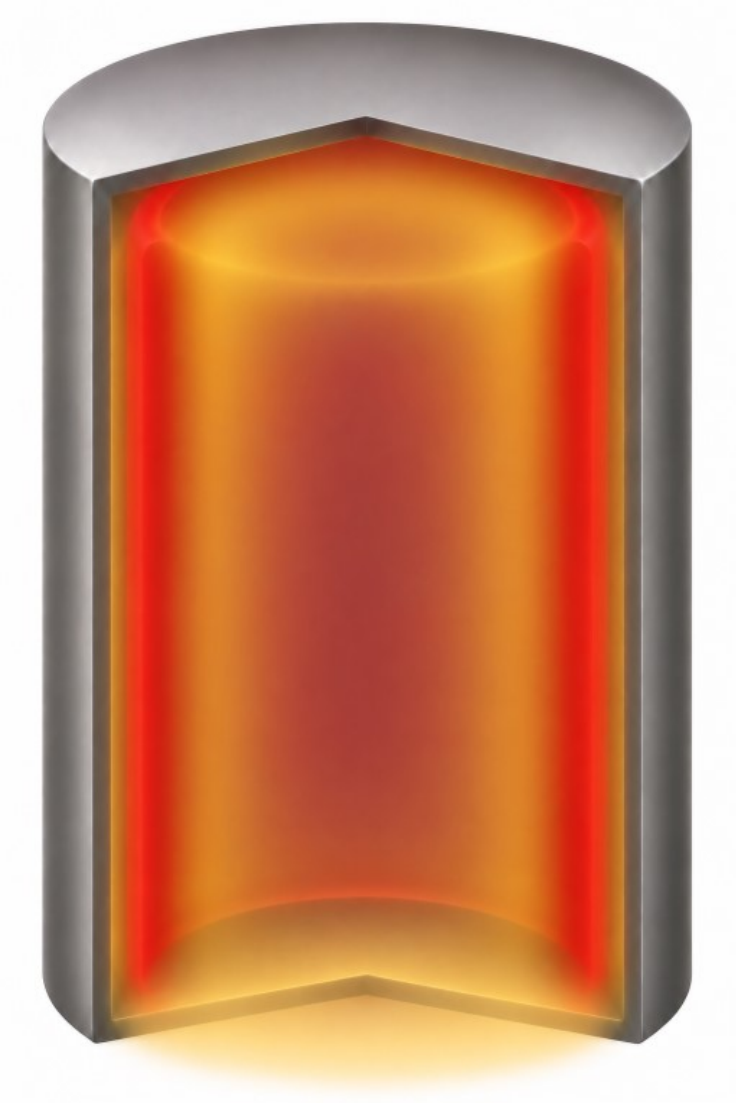

**Fig.6** 3D configuration of the MMD and its confined plasma. Gray: superconducting vacuum vessel; red: superconducting coil; orange: confined plasma.

The MMD device’s superior confinement performance comes with a key drawback of potential ash removal challenges. Non-fusion impurities accumulated in plasma can enhance bremsstrahlung radiation, reduce plasma density, raise required heating power, suppress net fusion power, and ultimately quench self-sustaining deuterium combustion[30]. Still, the extremely high triple product of MMD corresponds to a considerably high allowable impurity fraction, ensuring excellent operational stability.

The limiter in Fig. 3 is located at the coil’s geometric center, posing major challenges for mechanical installation and thermal management. In future iterations, the DEGS code framework will be modified to relocate the limiter to the central position at the vacuum vessel bottom. Full coil levitation can still be achieved via the strong magnetic force from the ~10 T background field in the bottom annular gap. This MMD design removes the need for conventional dipole lifting coils, completely avoiding their associated field line distortion and symmetry degradation.

## 6. Conclusion

To achieve D-D fusion ignition conditions, we propose the MMD confinement concept and perform comprehensive numerical simulations. In magnetic field design, the cylindrical coil provides a higher confinement field for fusion-grade plasma than the tubular coil, delivering a peak magnetic field of 3 T at 60 MA excitation current. For the MHD simulation, the Garnier cosine pressure profile probing function is adopted, which predicts a peak plasma pressure of 5 MPa, a peak beta value of 4.79, a peak plasma density of $2.97×10^{20}$ $m^{-3}$, a peak ion temperature of 52.6 keV, and an energy confinement time of 56.4 s. The corresponding triple product meets the fusion ignition criterion. The calculated net D-D fusion power reaches 9.4 MW with a fusion gain Q of 0.66, requiring continuous external auxiliary heating for steady-state operation. When secondary fusion reactions of bred tritium accumulate to a 1.5% fraction, steady-state self-sustaining fusion without external heating becomes achievable, delivering a fusion power of 161.96 MW under the same plasma parameters. The MMD configuration features an extremely compact layout, offering a promising pathway to resolve conventional dipole coil challenges including active levitation. It provides superior magnetic symmetry and closed field line integrity, with a drastically reduced device footprint that substantially enhances engineering feasibility.

## Appendix A. Methods

The detailed definitions of each performance parameter listed in Table 1 are specified as follows[29]：

$$\begin{cases} \quad P_{\text{fus}} = \int \left[ n_D^2 \langle \sigma v \rangle_{\text{DD}} E_{\text{fus}}/2 + n_{\text{D}} n_{\text{T}} \langle \sigma v \rangle_{\text{DT}} E_{\text{fus}} \right] dV, \\ \langle \sigma v \rangle_{DD} = 2.33 \times 10^{-2} \ T^{-2/3} \exp\left(-18.76 T^{-1/3}\right) \quad (\text{m}^3/\text{s}) \\ \langle \sigma v \rangle_{DT} = 3.68 \times 10^{-18} T^{-2/3} \exp\left(-19.94 T^{-1/3}\right) \quad (\text{m}^3/\text{s}) \end{cases} \tag{3}$$

Here, $T$ denotes the ion temperature in units of keV, and the fusion reactivity is truncated in the edge region where $T<0.5$ keV. $E_{fus}=3.65$ MeV is the average energy release per D-D fusion reaction, averaged over the two equal-probability D-D reaction branches. $E_{fus}=17.6$ MeV is the energy released by the D-T fusion reaction. The global fusion power $P_{fus}$ for the MMD configuration, which is listed in Table 1, is derived by performing a full-volume integration of the local fusion power density across all plasma domains located inside and outside the coil structure shown in Figure 3. $n_D$ is the deuterium ion density, under the pure deuterium plasma assumption where $n_D=n_e$. $dV=2\pi \text{RdRdZ}$ is the axisymmetric volume element for the magnetic dipole configuration. The total self-heating power deposited by all charged fusion products generated from both D-D reaction branches is directly proportional to the total fusion power[29]:

$$P_\alpha = f_{\text{ion}} P_{\text{fus}}/2 \tag{4}$$

Here, the parameter $f_{ion}=0.66$ denotes the average fractional energy carried by charged fusion products, averaged over the two equal-probability D-D reaction branches; $f_{ion}=0.2$ is the fractional energy carried by charged D-T fusion products. The factor of 1/2 in Eq. (4) is introduced under the physical assumption that only half of the total kinetic energy carried by fusion product ions is deposited and utilized for plasma bulk heating. The total radiation loss power $P_{rad}$, which includes both thermal bremsstrahlung power $P_{brems}$ and synchrotron radiation power $P_{cycl}$ is formulated as[29]:

$$\begin{cases} P_{\text{brems}} = \int C_{\text{brems}} n^2 \sqrt{T} \, dV, \\ P_{\text{cycl}} = \int 6.21 \times 10^{-21} B^2 n T \left(1 + \frac{T}{146}\right) dV, \\ P_{\text{rad}} = P_{\text{brems}} + P_{\text{cycl}} \end{cases} \tag{5}$$

Here, the bremsstrahlung radiation coefficient is set to $\text{C}_{\text{brems}}=5.39\times10^{-37}\text{Wm}^3(\text{keV})^{-1/2}$, corresponding to the pure deuterium plasma assumption. For the synchrotron (cyclotron) radiation formulation, the magnetic field strength $B$ is in units of Tesla (T), the plasma number density $n$ is in units of $\text{m}^{-3}$.The formal definitions of the energy confinement time $\tau_E$, the total plasma thermal stored energy $W_{total}$, and the energy confinement loss power $P_{loss}$ are given as follows[29]:

$$\begin{cases} \tau_E = 0.1736\,\frac{a^2}{D}, \\ W_{\text{total}} = \frac{3}{2}\int p\,dV, \\ P_{\text{loss}} = \frac{W_{\text{total}}}{\tau_E} \end{cases} \tag{6}$$

Here,$D$=$7.05×10^{-4}$ $m^2/s$ denotes the Bohm-type cross-field diffusion coefficient, and $a$=0.735m is the half-width of the plasma column at the midplane. The expressions for the external heating power required to sustain the steady-state plasma operation and the corresponding fusion energy gain factor are presented as follows[29]:

$$\begin{cases} P_{\text{heat}} = P_{\text{loss}} + P_{\text{rad}} - P_{\alpha} \\ Q = \frac{P_{\text{fus}}}{P_{\text{heat}}} \end{cases} \tag{7}$$

Under the assumption of constant plasma density, the tritium ion content is increased from 0% to 1.9%, with the remaining ion species substituted by deuterium ions, and the corresponding fusion parameters are summarized in Table 2. In practical operation, protons and helium-3 ions generated from deuterium-deuterium fusion reactions will also be doped into the bulk plasma. Nevertheless, since their influence on fusion parameters is far less significant than that of tritium ions, these species are not further considered in the present work. The variable X in Table 2 denotes the volume fraction of tritium ions in the plasma.

Table 2 Influence of Tritium Ion Concentration on Fusion Performance Parameters

| X(%) | $P_{fus\text{-}DD}$(MW) | $P_{fus\text{-}DT}$(MW) | $P_{fus\text{-}total}$(MW) | $P_{\alpha}$(MW) | $P_{heat}$(MW) | Q |
| --- | --- | --- | --- | --- | --- | --- |
| 0 | 9.396 | 0 | 9.396 | 3.1 | 14.162 | 0.66 |
| 0.1 | 9.377 | 10.33 | 19.71 | 4.12 | 13.14 | 1.5 |
| 0.2 | 9.358 | 20.65 | 30.01 | 5.14 | 12.121 | 2.48 |
| 0.3 | 9.339 | 30.94 | 40.28 | 6.16 | 11.104 | 3.63 |
| 0.4 | 9.321 | 41.21 | 50.53 | 7.17 | 10.088 | 5.01 |
| 0.5 | 9.302 | 51.47 | 60.77 | 8.19 | 9.075 | 6.7 |
| 0.6 | 9.283 | 61.7 | 70.98 | 9.2 | 8.064 | 8.8 |
| 0.7 | 9.264 | 71.91 | 81.17 | 10.21 | 7.055 | 11.51 |
| 0.8 | 9.246 | 82.1 | 91.34 | 11.21 | 6.048 | 15.1 |
| 0.9 | 9.227 | 92.27 | 101.49 | 12.22 | 5.043 | 20.13 |
| 1 | 9.209 | 102.41 | 111.62 | 13.22 | 4.04 | 27.63 |
| 1.1 | 9.19 | 112.54 | 121.73 | 14.22 | 3.039 | 40.05 |
| 1.2 | 9.171 | 122.65 | 131.82 | 15.22 | 2.04 | 64.61 |
| 1.3 | 9.153 | 132.74 | 141.89 | 16.22 | 1.044 | 135.96 |
| 1.4 | 9.134 | 142.8 | 151.94 | 17.21 | 0.049 | 3109.84 |
| 1.5 | 9.116 | 152.85 | 161.96 | 18.21 | -0.944 | ignition |
| 1.6 | 9.097 | 162.87 | 171.97 | 19.2 | -1.934 | ignition |
| 1.7 | 9.079 | 172.87 | 181.95 | 20.19 | -2.923 | ignition |
| 1.8 | 9.06 | 182.86 | 191.92 | 21.17 | -3.91 | ignition |
| 1.9 | 9.042 | 192.82 | 201.86 | 22.16 | -4.894 | ignition |
| 50 | 2.39 | 2586.2 | 2588.6 | 257.93 | -240.67 | ignition |

## Acknowledgement

This work was supported by the Doctoral Research Foundation of East China University of Technology (Grant No. 110-1410002033), and the Open Project Program of the National Key Laboratory of Uranium Resources Exploration-Mining and Nuclear Remote Sensing (Grant No. NKLUR-2025-ZD-008).

## Author contributions

J.H. Li conceived the original concept, supervised the entire project, and revised the manuscript. J.J. Wang wrote the original draft of the manuscript and performed all the numerical simulations. T. Liu developed the dedicated computer code DEGS. G.S. Zhang provided academic supervision and guidance for this research.

## Competing interests

The authors declare no competing interests.